\documentclass[fleqn,usenatbib]{mnras}

\usepackage{newtxtext,newtxmath}
\usepackage[T1]{fontenc}
\DeclareRobustCommand{\VAN}[3]{#2}
\let\VANthebibliography\thebibliography
\def\thebibliography{\DeclareRobustCommand{\VAN}[3]{##3}\VANthebibliography}
\usepackage{graphicx}
\usepackage{amsmath}
\usepackage{fix-cm}

\title[Non-circular gas orbits in gas-rich UDGs]{The low rotation speeds of gas-rich UDGs cannot be explained by non-circular gas orbits}
\author[F. E. F. Neal, D. Dado \& K. A. Oman]{
Freya E. F. Neal, $^{1}$\thanks{E-mail: freyaneal@gmail.com}
Diego Dado,$^{1,2}$\thanks{E-mail: diego.dado2@durham.ac.uk}
Kyle A. Oman,$^{1,2}$\thanks{E-mail: kyle.a.oman@durham.ac.uk}
\\
$^{1}$ Institute for Computational Cosmology, Department of Physics, Durham University, South Road, Durham DH1 3LE, UK \\
$^{2}$ Centre for Extragalactic Astronomy, Department of Physics, Durham University, South Road, Durham DH1 3LE, UK 
}

\date{Accepted XXX. Received YYY; in original form ZZZ}
\pubyear{\the\year{}}

\begin{document}
\label{firstpage}
\pagerange{\pageref{firstpage}--\pageref{lastpage}}
\maketitle

\begin{abstract}
A population of H\,\textsc{i}-rich ultra-diffuse galaxies (UDGs) apparently lie well off of the baryonic Tully-Fisher relation (BTFR). Taken at face value this leads to surprising conclusions, such as implied baryon fractions near unity. We adopt the ansatz that they should have higher rotation speeds than have been measured, such that they lie on the BTFR, and explore a means to drive a systematic bias in the measurements to such low speeds. Elliptically-elongated galaxy discs can lead to over- or underestimated rotation speed measurements, depending on viewing angle but with equal probability, when axisymmetry is incorrectly assumed. We show that a surface brightness- and inclination-selected sample, like the UDGs lying off of the BTFR, can break the symmetry and lead to systematic underestimates of the rotation speed. Although this bias can in principle be strong enough to explain the BTFR outliers, we show that under conservative assumptions for the geometry and structure of the UDG population the bias becomes too weak to reconcile them with it. We conclude that non-axisymmetric geometry alone is not sufficient to explain why (some) UDGs do not seem to follow an otherwise tight scaling relation.
\end{abstract}


%2611.14635: FRIDA

\section{Introduction}
\label{sec:intro} 
The baryonic Tully-Fisher relation \citep[BTFR;][]{2000ApJ...533L..99M, 2018MNRAS.474.4366P, 2019MNRAS.484.3267L, 2021MNRAS.508.1195P} is a tight correlation between the `baryonic mass', $M_{\mathrm{bar}}$, and rotation speed, $v_\mathrm{rot}$, of late type galaxies. In this context baryonic mass is usually defined as the stellar mass, $M_{\star}$, plus atomic gas traced by H\,\textsc{i} 21-cm emission with a correction for helium: $M_\mathrm{bar}=1.33M_{\mathrm{HI}} + M_{\star}$. The factor of $1.33$ assumes a near-primordial abundance ratio; a factor of $1.4$ is sometimes used under the assumption of some helium enrichment. The radial acceleration relation \citep{2016PhRvL.117t1101M} and mass discrepancy-acceleration relation \citep{2004ApJ...609..652M} are closely related to the BTFR and can be regarded as its spatially-resolved generalizations.

Ultra-diffuse galaxies (UDGs) are a class of low surface brightness galaxies. Definitions vary \citep{2026PASA...43...31G}, but they were originally characterized by central surface brightnesses of $>24\,\mathrm{mag}\,\mathrm{arcsec}^{-2}$ in the $g$-band and effective radii $>1.5\,\mathrm{kpc}$ \citep{2015ApJ...798L..45V}. UDGs are found in galaxy clusters \citep[e.g.][]{2015ApJ...798L..45V}, in lower-mass groups, and in the field \citep[e.g.][]{2017ApJ...842..133L,2019MNRAS.488.2143P,2026A&A...707A.354S}. It is likely that UDGs arise through a variety of formation pathways \citep[see][for a review]{2026PASA...43...31G}. UDGs in clusters are gas deficient, have red colours and sometimes show signs of tidal stripping, while those in the field are gas-rich, star-forming and have blue colours \citep{2017ApJ...842..133L,2019MNRAS.488.2143P}. The latter are the topic of this work.

\citet{2019ApJ...883L..33M} highlighted six UDGs selected from the ALFALFA\footnote{Arecibo Legacy Fast ALFA (Arecibo L-band Feed Array).} survey. Rotation curves derived from Very Large Array (VLA) or Westerbork Synthesis Radio Telescope (WSRT) observations \citep[see also][]{2017ApJ...842..133L,2021ApJ...909...19G} placed all of them well above the BTFR. Follow-up efforts to obtain deeper and better-resolved observations, especially for AGC~114905, have not revised this conclusion \citep{2022MNRAS.512.3230M,2024A&A...689A.344M}. A larger sample of UDGs drawn from the FASH\,\textsc{i} survey studied by \citet{2026ApJ..1009....5Z} also seem to lie above the BTFR, however this must be interpreted with care as spatially-unresolved observations of the 21-cm spectral line were used to estimate rotation speeds. Using observations from the APERTIF\footnote{APERture Tile In Focus.} survey \citep{2022A&A...667A..38A} on the WSRT, \citet{2024A&A...692A.217S} also found that UDGs are systematically offset above the BTFR, although much less than the \citet{2019ApJ...883L..33M} sample. It is not clear that all UDGs are observed to be outliers from the BTFR, for example \citet{2025arXiv250915340D} find that KK~176 lies on the relation, and \citet{2026A&A...708A.122A} find that $3$ in their sample of $4$ UDGs lie on the BTFR. Regardless, understanding why those UDGs that are outliers from the BTFR do not follow an otherwise tight scaling relation is a compelling problem.

Taken at face value, UDGs that lie well above the BTFR appear to contain rather little dark matter. If the $v_\mathrm{rot}$ measurements faithfully trace the dark matter content of these UDGs, then they have baryon fractions $f_{\mathrm{bar}}=(M_{\mathrm{bar}}/M_{200\mathrm{c}})/(\Omega_{\mathrm{bar}}/\Omega_{\mathrm{m}})$ approaching or even exceeding $1$. $M_{\mathrm{200c}}$ is the virial\footnote{We adopt the convention that `virial' mass $M_{\mathrm{200c}}$ is defined as the mass within a sphere of radius $r_{\mathrm{200c}}$ enclosing a mean density $200$ times the critical density for closure, $\rho_\mathrm{crit}=3H^2/8\pi G$.} mass, and $\Omega_\mathrm{bar}\approx0.05$ and $\Omega_{\mathrm{m}}\approx0.31$ are the cosmic baryon and matter densities, respectively. This would imply that these galaxies have lost almost no baryons to processes like stellar feedback \citep{2020MNRAS.495.3636M,2023ApJ...947L...9H}, which is surprising for low-mass, star-forming galaxies \citep[][]{2017ARA&A..55..389T}. Furthermore, the baryon budget is almost entirely contained in the atomic gas phase with a small contribution from stars, leaving little room for a contribution from ionized gas. Finally, requiring dynamical stability provides a strong argument against very high baryon fractions \citep{2022MNRAS.514.4008S}.

Interpretations invoking departures from the fiducial cold dark matter cosmological model have been proposed \citep[e.g.][]{2023ApJ...958L..39N,2024A&A...689A.344M}. Alternatively, it has been argued that UDGs may occupy the low-concentration/high-spin tail of the dark matter halo distribution \citep{2019ApJ...883L..33M,2022ApJ...936..166K,2023MNRAS.522.1033B,2025MNRAS.538..775H}, but the expected abundance of haloes available to host them is difficult to reconcile with the observed abundance of UDGs off the BTFR \citep{2019ApJ...883L..33M}. However, for such physical interpretations to be supported it is crucial to be confident in the measured baryonic masses and rotation speeds. A critical assessment of these measurements is therefore warranted.

We focus our attention on the original \citet{2019ApJ...883L..33M} sample as the strongest outliers and therefore the most challenging to explain. This sample also has the advantage of having a well-defined selection. The parent ALFALFA sample has a mildly line width-dependent flux limit \citep{2011AJ....142..170H,2022MNRAS.509.3268O} and all `Code~1' sources in the SDSS footprint have optical counterparts identified \citep{2020AJ....160..271D}. The UDG subsample \citep{2017ApJ...842..133L} are selected to be diffuse (effective radius in the $r$-band $R_e \geq 1.5\,\mathrm{kpc}$) and to have low surface brightness ($\langle\mu\left(r, R_e\right)\rangle \geq 24\,\mathrm{mag}\,\mathrm{arcsec}^{-2}$). They are also isolated (projected separation of $>350 \,\mathrm{kpc}$ from any galaxy within $500\,\mathrm{km}\,\mathrm{s}^{-1}$ in the Arecibo General Catalogue) and restricted to distances $25<D/\mathrm{Mpc}<120$. This removes nearby sources with large distance uncertainties and distant sources that the large Arecibo beam ($3.5\,\mathrm{arcmin}$) would struggle to resolve from possible companions. The sample of \citet{2019ApJ...883L..33M} is further selected to be gas-rich ($\mathrm{M}_{\mathrm{HI}}\approx 10^9\,\mathrm{M}_\odot$) to facilitate radio synthesis observations, large ($R_e > 2\,\mathrm{kpc}$), to ease optical follow-up, and to have inclination estimates of $>30^\circ$.

The baryonic mass ($M_\mathrm{bar}$) measurements seem sufficiently secure. The galaxies are strongly gas-dominated ($M_{\mathrm{HI}}\gg M_{\star}$) so even large errors in $M_{\star}$ contribute small fractional errors to $M_{\mathrm{bar}}$. They have recession velocities $\gtrsim 1700\,\mathrm{km}\,\mathrm{s}^{-1}$ and therefore have distances determined from Hubble's law with small fractional uncertainties, and the isolation criterion reduces the likelihood of large peculiar velocities. This leaves little room for distance uncertainties larger than $\approx 10$~per~cent that could impact the $M_{\mathrm{bar}}$ measurement. Given this, their offset from the BTFR is likely better interpreted as their measured rotational velocities being low by a factor of $\approx2$--$4$ \citep[much more than the nominal scatter about the relation of $6$--$7$~per~cent;][]{2019MNRAS.484.3267L,2021MNRAS.508.1195P}, rather than their measured baryonic masses being too high.

The above considerations focus our attention on the measurement and interpretation of the $v_{\mathrm{rot}}$ measurements for UDGs lying above the BTFR. Either they must be revised upwards by over a factor of $2$, or else a convincing alternative explanation for the peculiar rotation speed of these UDGs must be formulated.

Inclination errors are an obvious source of uncertainty to consider. The outliers from the BTFR are selected for low apparent (i.e. not inclination-corrected) surface brightness. This can drive a bias toward face-on galaxies for which inclination corrections to the rotation speed are large and carry large uncertainties. The inclinations of UDGs lying off the BTFR have been scrutinized. \citet{2022MNRAS.514.4008S} argue that AGC~114905 would be dynamically unstable unless its dark matter fraction is higher than implied by its rotation curve \citep[but see][for a counter-argument]{2025MNRAS.538...60A}, and that an inclination closer to face-on resolves this tension. \citet{2024A&A...689L...3L} also argues for a lower inclination for AGC~114905, and that the UDGs offset from the BTFR resemble near face-on low-surface brightness galaxies that lie off the BTFR in the same sense. He also argues that distance errors may be important, using AGC~242019 as a case study. \citet{2021ApJ...909...19G} estimate lower inclinations for $3$ of the $6$ galaxies studied by \citet{2019ApJ...883L..33M}, and larger uncertainties for all of them. However, resulting corrections to the rotation speeds would only change their rotation speeds by $\lesssim50$~per~cent, and they also argue that their observed distribution of inclinations is strongly incompatible with that needed to reconcile the rotation speeds of the UDGs with the BTFR. Similarly, although they acknowledge that inclination errors could be very large for some galaxies, \citet{2023ApJ...947L...9H} claim that the UDGs lying off the BTFR in their sample cannot all be explained by inclination errors. \citet{2020MNRAS.495.3636M} demonstrated that their approach to inclination estimation reliably recovered the inclinations of synthetic observations of simulated galaxies, and deeper observations of AGC~114905 discussed by \citet{2022MNRAS.512.3230M} and \citet{2024A&A...689A.344M} did not significantly revise its inclination as determined from shallower observations. \citet{2026arXiv261114635M} further argue that a similarly-selected sample of $12$ UDGs observed at high resolution ($\approx 10''$) have a distribution of apparent inclinations compatible with a population of disc galaxies with random inclinations, once relevant selection biases are accounted for. We surmise that there is not yet a consensus on the ability of inclination errors alone to reconcile the UDG sample of \citet{2019ApJ...883L..33M}, and other similar outliers, with the BTFR.

In this work, we explore a possibility not previously discussed. If the UDGs in question have non-axisymmetric geometries\footnote{\citet{2021ApJ...909...19G} mention that the inclination distribution of these UDGs is incompatible with their hosting randomly-inclined, oblate-spheroidal H\,\textsc{i} discs, but focus on the possible inclination bias-driven origin of this observation. See also \citet{1992ApJ...392L..47F} for a discussion of the influence of non-axisymmetric discs in massive spirals on the scatter of the classical Tully-Fisher relation.}, this would drive non-circular motions in their gas kinematics, and systematic inclination errors. In combination with selection effects, this can lead to a potentially strong systematic offset above the BTFR.

This paper is organized as follows. In Section~\ref{sec:Illu} we present an analytic model to illustrate how non-axisymmetric geometry can drive a systematic offset from the BTFR. In Section~\ref{sec:real} we add more elements to our model to make it representative of a plausibly realistic UDG population and assess its (in)ability to explain the UDGs lying off the BTFR. We summarize our conclusions in Section~\ref{sec:conclusion}. 

\section{Elliptically-elongated discs and rotation speed bias}

\subsection{Illustrative model}
\label{sec:Illu} 

We first elaborate the variation in the `observed' rotation speed of an intrinsically elliptically-elongated disc under the erroneous assumption that it is actually circular. We will show that such a non-axisymmetric disc in combination with selection cuts inspired by those imposed in \citet{2017ApJ...842..133L} and \citet{2019ApJ...883L..33M} can produce a systematic bias towards underestimation of the rotation speed.
 
\subsubsection{The intrinsic disc}
\label{sec:intrinsic}

To this end, we create simple, analytic models of galaxies with thin, elliptically-elongated discs. They have $\arctan$ rotation curves and the orbital speed varies self-consistently along each elliptical ring. The model is defined by four parameters: the disc axis ratio $\frac{b}{a}$, the maximum of the rotation curve $\tilde{v}$, a scale radius $r_s$, and the intrinsic optical surface brightness\footnote{The dimensionless ratios discussed in this section are valid for either central surface brightnesses or surface brightnesses averaged within some isophotal aperture.} $\Sigma_\mathrm{true}$. We adopt a dimensionless unit system where $r_s=1$ and $\tilde{v}=1$, as we will initially express our model output in terms of ratios. We will re-scale to use physical units after exploring the behaviour of the model.

We create a circular gas disc with a rotation curve $v_c(r_c)=\frac{2}{\pi}\tilde{v}\arctan\left(r_c/r_s\right)$. We do not explicitly assume any specific gravitational potential, and the gas is assumed to be perfectly cold and pressureless. 

We label the radius and polar angle relative to the $x$-axis $(r_c,\phi)$, and the uniform circular speed at each radius $v_c(r_c)$. The disc is then `compressed' along the $y$-axis by a factor of $\frac{b}{a}$ (in both the position and the velocity coordinates). We assume that a stellar disc of the same shape and with intrinsic surface brightness $\Sigma_\mathrm{true}$ is overlaid on to the gas disc. This procedure does not fully capture some features of physical discs. For example, within approximately the scale radius of an exponential disc, isodensity contours are expected to be more elongated than the paths of closed elliptical orbits \citep{1992ApJ...392L..47F}. Since we focus on quantities at larger radii (approximately the effective radius) using the same elongation for the orbits and isodensity contours is sufficient for our purposes.

For any point in the resulting elliptically-elongated disc with radius $r$ and polar angle $\phi$, the equivalent circular disc radius is:
\begin{equation}
    r_c\left(r,\phi\mid\frac{b}{a}\right)= r\sqrt{1+\left(\left(\frac{b}{a}\right)^{-2} -1\right)\sin^2{\phi}},
	\label{eq:rc}
\end{equation}
and the elliptical disc polar and radial velocities are:
\begin{align}
    v_r\left(r,\phi\mid\frac{b}{a},\tilde{v}\right)&= -v_c(r_c)\left(1 - \frac{b}{a} \right)\sin{\phi}\cos{\phi}\\
    v_\phi\left(r,\phi\mid\frac{b}{a},\tilde{v}\right)&= v_c(r_c)\left(1 + \left(\frac{b}{a} - 1\right)\cos^2{\phi}\right)
    \label{eq:vr-vphi}
\end{align}

To quantify the error in the rotation speed when the model is `observed' assuming a circular disc geometry, we require a definition for the `true' rotation speed associated with a given elliptical ring. We take this to be the fundamental ($m=0$) term in the harmonic decomposition of the ring's orbital speed, which contains only $m=0$ and $m=2$ terms by construction. The `true' rotation speed is then:
\begin{equation}
    v_\mathrm{true}\left(r, \phi \mid \frac{b}{a}, \tilde{v}\right)=\frac{1}{2}\left(1+\frac{b}{a}\right)v_c(r_c)
	\label{eq:vtrue} 
\end{equation}

\subsubsection{The apparent disc}
\begin{figure}
	\includegraphics[width=\columnwidth]{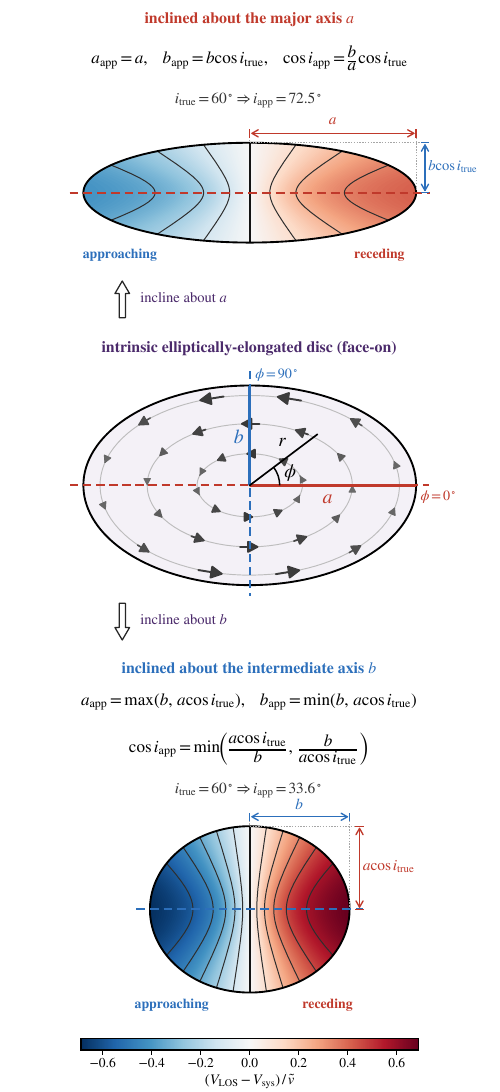}
    \caption{Schematic visualization of inclinations around the two principal axes, major and intermediate, considered in our illustrative model. The elliptically-elongated disc is seen face-on in the middle diagram. Its $(r,\phi)$ coordinate system and the (intrinsic) major and intermediate axes $a$ and $b$ of the disc are labelled. The disc is also shown as seen after being inclined around the major axis (upper diagram) or intermediate axis (lower diagram). The projections of the principal axes and the apparent inclination as determined from these under the assumption of a thin, circular disc are labelled on these diagrams.}
    \label{fig:schematic}
\end{figure}

We next quantify the apparent rotation speed of the gas in this disc when it is incorrectly assumed to be intrinsically circular as a function of inclination angle, along with the corresponding apparent surface brightness of the optical disc. To build intuition, we consider only inclinations along two orthogonal directions corresponding to the major and intermediate axes, as illustrated in Fig.~\ref{fig:schematic}; we will discuss other viewing angles in Sec.~\ref{sec:conclusion}. When inclined around the intrinsic major axis, gas that is at its apocentre and therefore slowest orbital speed (for its elliptical ring) lies along the kinematic major axis in projection, and the kinematic and apparent geometric major axes are perfectly aligned. Conversely, inclination around the intrinsic intermediate axis places gas that is at its pericentre and therefore has the largest orbital speed along the kinematic major axis. In this case, it is noteworthy that the kinematic and apparent geometric major axes may not be aligned.

\begin{figure}
	\includegraphics[width=\columnwidth]{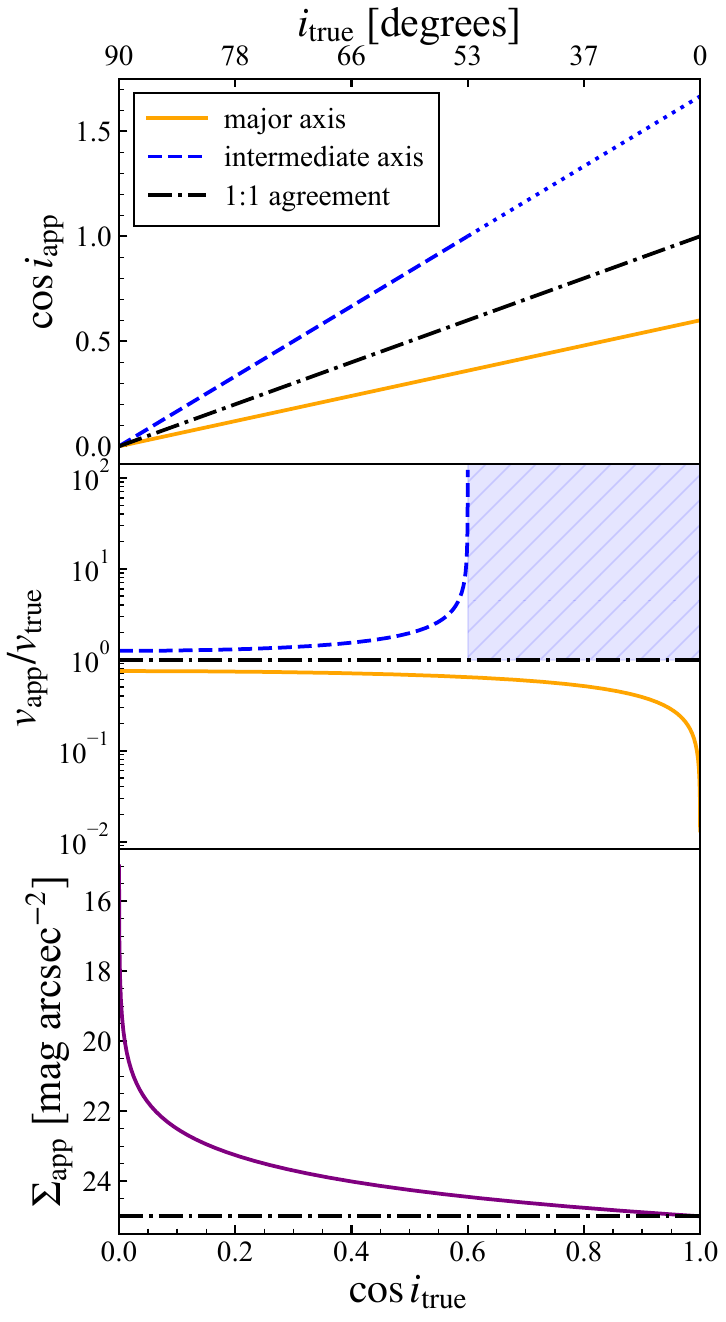}
    \caption{The variation in the apparent inclination, rotation speed and surface brightness of an elliptically-elongated ($\frac{b}{a}=0.6$) thin gas disc as a function of the true inclination about its major and intermediate axes when it is assumed that the disc is axisymmetric. \textit{Upper panel:} The trend in apparent inclination determined from the projected axis ratio when the galaxy is inclined around the major (solid line) or the intermediate (dashed line) axis. Inclination is overestimated ($\cos i_{\mathrm{app}}$ too low) when the galaxy is inclined around the major axis and underestimated ($\cos i_{\mathrm{app}}$ too high) when it is inclined around the intermediate axis. The dotted line indicates the range in inclination when the geometric major axis in projection is perpendicular to the kinematic major axis in projection, implying an unphysical $\cos i_{\mathrm{app}}>1$ (the axisymmetric disc assumption is clearly invalid in this regime). \textit{Middle panel}: The trend in apparent relative to true rotation speed when the galaxy is inclined around the major (solid line) or the intermediate (dashed line) axis. The rotation speed is overestimated when the galaxy is inclined around the intermediate axis and underestimated when it is inclined around the major axis. The shaded region represents the range of inclinations where the geometric and kinematic major axes are perpendicular, making the assumption of a circular disc untenable. \textit{Lower panel:} The trend in the apparent surface brightness -- which is independent of the inclination axis -- with inclination. The surface brightness of the disc seen face-on is marked with the dash-dotted line.} 
    \label{fig:app_quantities}
\end{figure}

We distinguish between the `true' inclination $i_\mathrm{true}$ and the `apparent' inclination $i_\mathrm{app}$ that an observer assuming a thin circular disc would infer from the apparent axis ratio:
\begin{equation}
    \cos{i_\mathrm{app}} = \frac{b_\mathrm{app}}{a_\mathrm{app}} = 
\begin{cases}
\frac{b}{a}\cos{i_\mathrm{true}} \\ \quad \text{inclined around major axis,} \\
\left(\frac{b}{a}\right)^{-1}\cos{i_\mathrm{true}} \\ \quad \text{inclined around intermediate axis}.
\end{cases}
\end{equation}
The relationship between $i_\mathrm{true}$ and $i_\mathrm{app}$ for an illustrative example with $\frac{b}{a}=0.6$ is shown in the upper panel of Fig.~\ref{fig:app_quantities}. The apparent inclination is always overestimated ($\cos{i_\mathrm{app}}$ too low) when inclined around the major axis, and underestimated ($\cos{i_\mathrm{app}}$ too high) when inclined around the intermediate axis. We also remark that low inclinations around the intermediate axis result in cases where the kinematic major axis lies along the (apparent) geometric intermediate axis; in Fig.~\ref{fig:app_quantities}, these have unphysical values $\cos{i_\mathrm{app}} > 1$ and are distinguished with a dotted line style. In these cases, it would be clear to the observer that a circular disc assumption is invalid. For $\cos{i_\mathrm{app}} \leq 1$, the kinematic and geometric major axes would be parallel, as for inclination about the major axis.

Under the same assumption of a thin circular disc, an observer could measure the line-of-sight velocity along the kinematic major axis, then correct the rotation amplitude by a factor of $1/\sin(i_\mathrm{app})$ to account for inclination. (This is a simplistic measurement; we will explore the more realistic case of fitting along tilted rings in Sec.~\ref{sec:real}.) This leads to an incorrectly inferred (inclination-corrected) rotation speed $v_\mathrm{app}$:
\begin{align}
    v_\mathrm{app}&\left(r, i_\mathrm{true}\mid\frac{b}{a},\tilde{v}\right) = \notag\\
    &\begin{cases} v_\phi\left(\phi=0\right) \frac{\sin{i_\mathrm{true}}}{\sin{i_\mathrm{app}}} \;& \text{inclined around major axis} \\
    v_\phi\left(\phi=\frac{\pi}{2}\right) \frac{\sin{i_\mathrm{true}}}{\sin{i_\mathrm{app}}} \;& \text{inclined around intermediate axis.}
    \end{cases}
\end{align}
The second panel of Fig.~\ref{fig:app_quantities} shows that the error in the rotation speed $v_\mathrm{app}/v_\mathrm{true}$ of the disc diverges with decreasing inclination (increasing $\cos i_\mathrm{true}$) along each axis. The shaded region is where $\cos{i_\mathrm{app}} > 1$, indicating the incompatibility between the kinematic and geometric major axes described above. We remark that when the disc is inclined around the major axis, the rotation speed fit around an inclined circular ring underestimates the inclination-uncorrected circular speed, and the inclination correction is also underestimated, compounding the error. Conversely, when the inclination is around the intermediate axis the fit overestimates the rotation speed and the inclination correction is overestimated, again compounding the error but in the opposite sense.

Finally, since we are interested in the bias that a selection on apparent surface brightness \citep[as in][]{2017ApJ...842..133L} may drive, we evaluate the apparent surface brightness $\Sigma_\mathrm{app}$ relative to the intrinsic surface brightness $\Sigma_\mathrm{true}$ of our models\footnote{We use $\log$ to denote the base-10 logarithm.}:
\begin{equation}
    \Sigma_\mathrm{app} - \Sigma_\mathrm{true} = 2.5\log\left({\cos{i_\mathrm{true}}}\right),
    \label{eq:Sig_app}
\end{equation} 
shown in the lower panel of Fig.~\ref{fig:app_quantities}. When the disc is face-on ($i_\mathrm{true}=0$), the surface brightness is $\Sigma_\mathrm{true}$, and the surface brightness increases as the disc is inclined -- the trend with inclination is the same independent of the axis around which the disc is inclined. We never correct the apparent surface brightness for inclination effects since this best aligns with the selection cuts applied to the relevant observations.

\begin{figure}
	\includegraphics[width=\columnwidth]{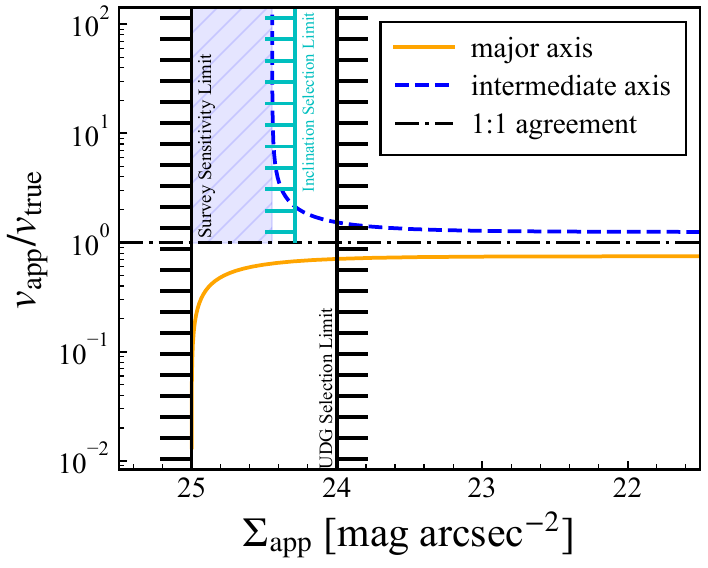}
    \caption{The apparent rotation speed of an elliptically-elongated thin gas disc with $\frac{b}{a}=0.6$ as a function of its apparent surface brightness, for inclination around the intermediate (dashed line) or major (solid line) axis. The shaded region marks where the apparent disc geometry is incompatible with the assumption of a thin axisymmetric disc. The selection effects in a notional survey are marked with hatched lines: a lower limit on surface brightness ($25\,\mathrm{mag}\,\mathrm{arcsec}^{-2}$) imposed by surface brightness sensitivity, an upper surface brightness limit for UDGs ($24\,\mathrm{mag}\,\mathrm{arcsec}^{-2}$), and an inclination cut of $i_\mathrm{app}\geq30^{\circ}$ corresponding to an apparent surface brightness (see Fig.~\ref{fig:app_quantities}). Discs with $\frac{b}{a}=0.6$ inclined around the major axis never have an apparent inclination $<30^{\circ}$.} 
    \label{fig:verr_Sigma}
\end{figure}

The relationship between $\Sigma_\mathrm{app}$ and the deviation of $v_\mathrm{app}$ from $v_\mathrm{true}$ (determined from the asymptotic values implied by an $\arctan$ function fit to the velocities along the apparent major axis and the `true' $\arctan$ functions underpinning the models) is shown in Fig.~\ref{fig:verr_Sigma}, again for an illustrative value of $\frac{b}{a}=0.6$. We mimic a UDG sample selection that is constrained between the limiting surface brightness sensitivity of a nominal survey and the bound at the bright end to be considered a UDG. To illustrate, we choose a value of $\Sigma_\mathrm{true}=25\,\mathrm{mag}\,\mathrm{arcsec}^{-2}$, a limiting surface brightness sensitivity at the same value, and a maximum surface brightness for UDGs of $24\,\mathrm{mag}\,\mathrm{arcsec}^{-2}$. A galaxy's apparent surface brightness can only increase from its true value, so all model galaxies are above the limiting depth by construction, but we will explore the effect of a distribution of intrinsic surface brightnesses that allows galaxies to scatter into the selection range below.

We apply an additional selection to reject galaxies with apparent inclinations $i_\mathrm{app}<30^\circ$ to mimic samples selected for kinematic modelling. When inclined around the major axis, the apparent inclination is always greater than $30^\circ$ (for this $\frac{b}{a}=0.6$ example); however, this selection does restrict the range of allowed surface brightnesses (corresponding to a range of apparent inclinations) for models inclined around the intermediate axis. These schematic selection ranges are shown in Fig.~\ref{fig:verr_Sigma}. 

This demonstrates that a sufficiently intrinsically elliptically-elongated disc ($\frac{b}{a}=0.6$), when suitably inclined and analysed while erroneously assuming circular symmetry, can asymmetrically bias $v_\mathrm{app}$ away from $v_\mathrm{true}$. This effect can result in an underestimation as large as $\frac{v_\mathrm{app}}{v_\mathrm{true}}\approx\frac{1}{10}$, enough to encompass the ratio of the measured velocities of the UDGs lying off the BTFR highlighted by \citet{2019ApJ...883L..33M} and the velocities predicted by the BTFR given their baryonic masses (a factor of $\approx\frac{1}{4}$ to $\frac{1}{2}$).

\subsubsection{Population-level rotation speed bias}
\label{subsec:pop_bias}

\begin{figure}
	\includegraphics[width=\columnwidth]{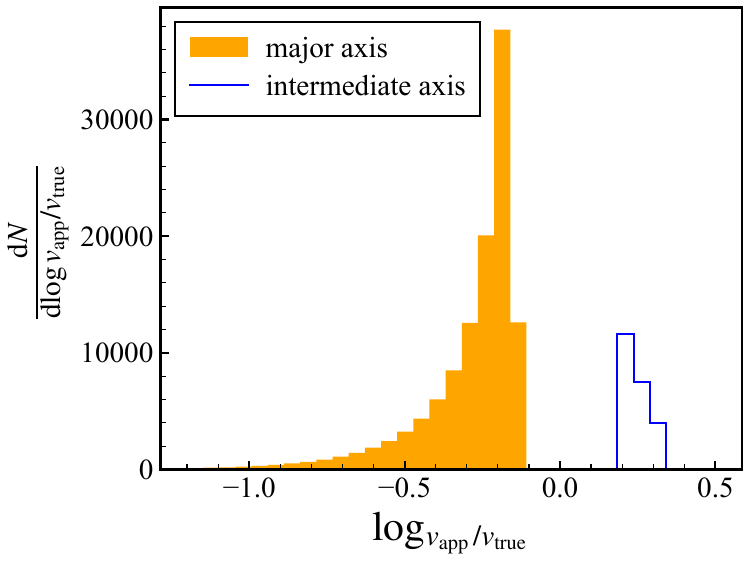}
    \caption{The distribution of apparent rotation speeds $v_{\mathrm{app}}$ under the assumption of a thin axisymmetric disc relative to true rotation speeds $v_{\mathrm{true}}$ for a population of `observed' galaxies (following selection cuts illustrated in Fig.~\ref{fig:verr_Sigma}). All have intrinsic axis ratios $\frac{b}{a}=0.6$ and $\Sigma_{\mathrm{true}}=25\,\mathrm{mag}\,\mathrm{arcsec}^{-2}$. Galaxies inclined around the major axis have underestimated velocities (filled histogram) while those inclined around the intermediate axis are less frequent under the given selection cuts and have overestimated velocities (open histogram).}
    \label{fig:ana_hist}
\end{figure}

We must next determine the strength of the systematic bias at the population level. To continue building intuition, we keep the intrinsic axis ratio fixed to $\frac{b}{a}=0.6$ and the intrinsic (face-on) surface brightness fixed to $\Sigma_\mathrm{true}=25\,\mathrm{mag}\,\mathrm{arcsec}^{-2}$. We impose a uniform distribution of galaxy orientations by sampling inclination angles at equal intervals in $\cos i_\mathrm{true}$. We evaluate equal numbers of models inclined around the major and intermediate axes (orientations intermediate between these two cases will be discussed below). We generate a mock population of $20\,000$ galaxies and apply the same $24 \leq \Sigma_{\mathrm{app}}/\mathrm{mag}\,\mathrm{arcsec}^{-2} \leq 25$ surface brightness and $i_{\mathrm{app}}\geq 30^{\circ}$ apparent inclination cuts described above. We also discard the $4\,000$ model galaxies where inclination around the intermediate axis results in $\cos{i_\mathrm{app}} > 1$ (i.e. the kinematic major axis is perpendicular to the geometric major axis in projection). The distribution of apparent gas rotation speeds relative to the true rotation speed, $v_\mathrm{app}/v_\mathrm{true}$, for this `UDG-selected' population is shown in Fig.~\ref{fig:ana_hist}.

There is a clear observational bias toward rotation speed underestimates for galaxies with elliptically-elongated discs under these selection cuts: $6\,020$ galaxies remaining in the sample have underestimated velocities, compared with only $1\,216$ with overestimated velocities. This means that the low-surface brightness selection that defines UDGs can, at least qualitatively, lead to a bias in their velocities that would preferentially offset them to lower velocities relative to the baryonic Tully-Fisher relation. The typical error in this example is a large underestimate (median $v_{\mathrm{app}}/v_{\mathrm{true}}=0.625$), comparable to the offsets of the BTFR outliers highlighted by \citet{2019ApJ...883L..33M} from the relation (about a factor of $0.25$ to $0.5$). However, this is still under the assumption of fixed $\frac{b}{a}=0.6$ and $\Sigma_{\mathrm{true}}=25\,\mathrm{mag}\,\mathrm{arcsec}^{-2}$. We have also glossed over the 24~per~cent of the galaxy population ($4\,804$ galaxies) removed by the inclination cut, and the further 20~per~cent ($4\,000$ galaxies) removed by the condition that $\cos i_\mathrm{app}\leq 1$. These galaxies nevertheless lie within the selected surface brightness interval and would therefore be `observable'. We will return to this prediction of our model below. 

\subsection{More realistic model}
\label{sec:real}

Having established that non-axisymmetric geometry can produce a rotation speed bias under UDG-like selection criteria for a self-similar and idealized UDG population, we next add complexity to our modelling to determine whether the bias could persist at a level relevant for outliers from the BTFR for more realistic distributions of galaxy properties. We also adopt a more observationally-motivated (but simplified) analysis pipeline.

To add realism to our model galaxies, we build on the method described in Section~\ref{sec:intrinsic} by replacing single fixed values for $\frac{b}{a}$ and $\Sigma_\mathrm{true}$ with distributions of values. We also drop the thin disc assumption by introducing a distribution of disc thicknesses, $\frac{c}{a}$. We re-scale $r_s$ and $\tilde{v}$ from dimensionless units to realistic values. Finally, we move to using simple tilted-ring fits to measure velocities, rather than determining them analytically.

We turn to the literature for inspiration to define the relevant distributions. Our goal is not to construct fully realistic mock galaxies but rather to investigate how the input distributions translate into reinforcing or diluting the bias outlined in Sec.~\ref{subsec:pop_bias}.

Due to their defining property of an optical surface brightness just above the detection threshold of wide-field surveys, what is securely known about the distributions of the intrinsic surface brightnesses and shapes of UDGs is limited. We therefore use a mixture of well-motivated theoretical predictions and some speculation to inform the distributions that we assume for the intrinsic properties of our model galaxies. Where we make speculative choices, we err on the side of being conservative in the sense that our choices tend towards maximizing the resulting bias. If the bias is too weak to explain the observed outliers from the BTFR under these `optimistic' assumptions, then relaxing them will not help. Although the structural properties of galaxies generally are correlated, and this almost certainly holds for UDGs, given that the distributions themselves are already very uncertain for UDGs, we do not attempt to model their covariance.

We base our estimate for the distribution of $\frac{b}{a}$ from the APOSTLE \citep[][]{2016MNRAS.457.1931S,2016MNRAS.457..844F} simulations. \citet{2018MNRAS.476.2168M} showed that both the stellar and gas components of dark matter-dominated\footnote{The UDGs lying off of the BTFR appear to be baryon-dominated in their dynamics within their observed rotation curve extent. However, under the ansatz that they follow the BTFR but are displaced from it by measurement errors, they are dark matter-dominated.} dwarfs are expected to align with and adopt the elongation of their dark matter halo. \citet{2019MNRAS.482..821O} showed that the same simulations reproduce the apparent axis ratio distribution of gas in faint dwarfs \citep[but not specifically UDGs, although there is some evidence that UDGs are more compact than late type dwarfs;][]{2019MNRAS.485.1036M}. We approximate the distribution shown in fig.~7 of \citet{2018MNRAS.476.2168M} as a constant in the interval $0.6\leq\frac{b}{a}\leq1$, and zero outside of it. The distribution of halo shapes in APOSTLE dwarfs is a consequence of galaxy formation in a $\Lambda$CDM cosmology and is therefore reasonably generic. For example, \citet[][see their fig.~4]{2019MNRAS.487.5272J} find similar elongations of the stellar component of low-mass galaxies ($0.55\lesssim\frac{b}{a}\lesssim0.9$). Dark matter haloes in the absence of a galaxy have somewhat more elongated shapes ($0.45\lesssim\frac{b}{a}\lesssim0.7$) in their central regions \citep{2018MNRAS.476.2168M}, but such low intermediate-to-major axis ratios seem incompatible with the observed shapes of low-mass galaxies \citep{2026OJAp....962091B,2026arXiv261116109D}, although we cannot currently rule them out for UDGs specifically.

\citet{2026OJAp....962091B} modelled the apparent optical (stellar) axis ratio distribution of dwarfs (again we caution: not specifically UDGs) observed in the GAMA\footnote{Galaxy And Mass Assembly.}, DESI\footnote{Dark Energy Spectroscopic Instrument.} and ALFALFA surveys. They inferred a $\frac{c}{a}$ distribution that peaks around $0.2$ (see their fig.~6, right panel). \citet{2018MNRAS.476.2168M} observe a correlation in the APOSTLE simulations between the stellar and gas disc axis ratios and the axis ratios of the dark matter halo, and \citet{2025ApJ...986..138K} find a similar correlation in the triaxiality between the stellar and dark matter haloes in dwarfs. For our purposes, we assume that this correlation is true and extends to the gas disc thicknesses and continue to model our stellar and gas discs with a common shape and orientation. We therefore approximate the distribution of $\frac{c}{a}$ in \citet{2026OJAp....962091B} with a uniform distribution in the interval $0.1\leq\frac{c}{a}\leq0.3$. Allowing for finite thickness ($\frac{c}{a}>0$) weakens the bias in the rotation speeds ($v_{\mathrm{app}}/v_{\mathrm{true}}$) compared with the razor-thin case, so keeping the discs relatively thin but thick enough to be plausible is the most `conservative' choice in the sense defined above. We remark that the inference of \citet{2026OJAp....962091B} for the $\frac{b}{a}$ distribution is more peaked towards $1.0$ than the one that we adopt, but that better mimicking this would also weaken the bias towards lower apparent velocities.

\begin{figure}
	\includegraphics[width=\columnwidth]{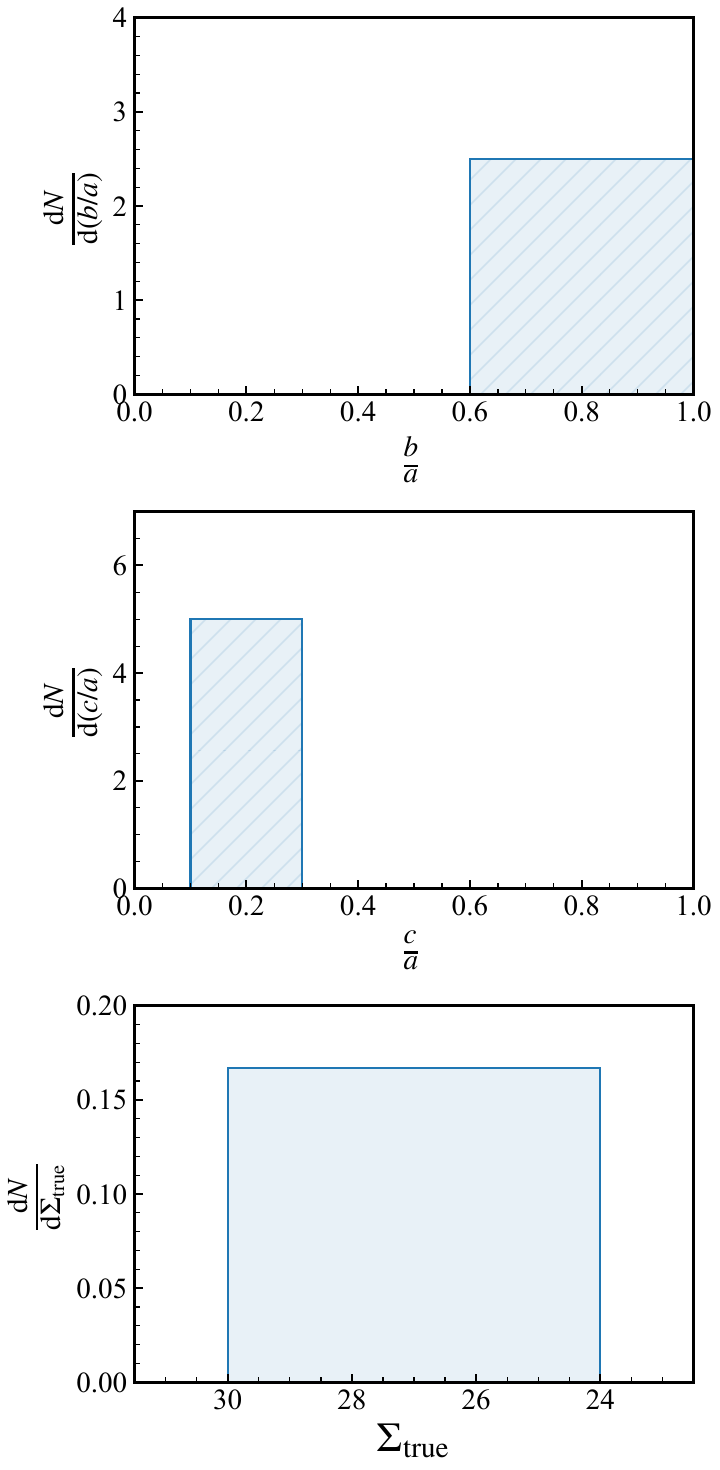}
    \caption{The distributions of the intrinsic properties of galaxies in our more realistic mock sample (Sec.~\ref{sec:real}). \textit{Upper panel:} The distribution of intermediate-to-major axis ratios, $\frac{b}{a}$. \textit{Middle panel:} The distribution of disc thicknesses (minor-to-major axis ratios), $\frac{c}{a}$. \textit{Lower panel:} The distribution of intrinsic surface brightnesses, $\Sigma_\mathrm{true}$.}
    \label{fig:dists}
\end{figure}

We show our assumed axis ratio distributions in Fig.~\ref{fig:dists}. In addition to being broadly consistent with the shapes of low-mass galaxies inferred by \citet{2026OJAp....962091B}, they are also consistent with the shapes inferred for $300\,000$ low-mass ($M_{\star}\approx 10^{9}\,\mathrm{M}_{\odot}$) $z\approx 0$ star-forming galaxies from Euclid DR1. \citet{2026arXiv261116109D} report typical values of $\frac{c}{a}\approx0.2\pm0.2$ (RMS scatter) and triaxialities $T=\left(1-\left(\frac{c}{a}\right)^2\right)/\left(1-\left(\frac{b}{a}\right)^2\right)\approx0.3\pm0.2$, implying typical values of $\frac{b}{a}\approx0.85$. We caution again that neither of these studies analyses UDGs specifically.

We assume a uniform distribution of intrinsic surface brightnesses in the interval $24\leq\Sigma_{\mathrm{true}}/\mathrm{mag}\,\mathrm{arcsec}^{-2}<27.5$. The limit at the bright end aligns with our adopted UDG selection limit, so any intrinsically brighter galaxies would be removed by this selection cut when viewed from any direction and are therefore irrelevant. The limit at the faint end is motivated by the largest increase in surface brightness that is possible for our thinnest model disc ($\frac{c}{a}=0.1$), which is $2.5\,\mathrm{mag}\,\mathrm{arcsec}^{-2}$ when seen edge-on, and the limiting surface brightness sensitivity of our nominal survey ($25\,\mathrm{mag}\,\mathrm{arcsec}^{-2}$). The truncation of the surface brightness distribution therefore does not introduce `edge effects' into the distribution of galaxies that survive our selection cuts. We defer discussion of the choice of a uniform distribution for $\Sigma_{\mathrm{true}}$ to Sec.~\ref{subsec:caveats}.

To find the distribution of apparent velocities of an `observationally selected' sample, we create a population of mock galaxies with properties sampled from the distributions in Fig.~\ref{fig:dists} (assumed to be uncorrelated), then generate synthetic observations of those galaxies, analyse those observations under the assumption of axisymmetry, and then apply selection cuts.

We first generate 6D galaxy models by setting up $50\,000$ gas particles that follow a cylindrically axisymmetric exponential radial density law in the $x$--$y$ plane. This exponential decay has scale radius $r_{s} = 3\,\mathrm{kpc}$. The particles also follow an exponential density law with scale height $h$ along the $z$-axis, with $h$ defined such that $\frac{h}{r_{s}} = \frac{c}{a}$. We also choose a physical value for the asymptotic maximum of the rotation curve of $\tilde{v} = 50\,\mathrm{km}\,\mathrm{s}^{-1}$. The choices of $r_{s}$ and $\tilde{v}$ only weakly influence our results through their influence on the effective radial range sampled by the disc and the corresponding range in velocities. Particles are assigned equal masses summing to $10^{9}\,\mathrm{M}_{\odot}$, and $10\,\mathrm{pc}$ smoothing lengths (FWHM, Wendland C2 smoothing kernel). Particles are assigned temperatures of $8\times10^{3}\,\mathrm{K}$ used to thermally broaden the spectral emission of the particles; no additional scatter in the particle velocities (that would also contribute to spectral broadening) is imposed. As before, we do not explicitly assume a potential. We impart no velocity to the particles in the vertical ($z$-axis) direction, but we do impose a mild decay in the rotation speed away from the disc midplane:
\begin{equation}
    v_{\phi}\left(r,\phi,z\mid\frac{b}{a},\tilde{v}\right)= \text{max}\left(v_{\phi}\left(r,\phi\mid\frac{b}{a},\tilde{v}\right) - 10 \,\mathrm{km} \,\mathrm{s}^{-1}\frac{|z|}{\mathrm{kpc}}, 0\right).
	\label{eq:vel_falloff}
\end{equation} 
We follow the same procedure of velocity and position coordinate compression by a factor of $\frac{b}{a}$ along the $y$-axis, as for the analytic model (Sec.~\ref{sec:intrinsic}).

We generate $2\cdot6^{3}=432$ mock galaxy observations with all combinations of six ellipticities and six thicknesses inclined at six angles around the two (major and intermediate) axes, uniformly sampled from the distributions in Fig.~\ref{fig:dists} and in $\cos i_{\mathrm{true}}$. We use the \textsc{martini} software package \citep[][]{2024JOSS....9.6860O} to produce mock 21-cm H\,\textsc{i} emission data cubes. The galaxies are all assumed to be at a distance of $45\,\mathrm{Mpc}$ and observed in a $2.5\,\mathrm{arcmin}$ ($\approx 30\,\mathrm{kpc}$) field of view sampled by $3\,\mathrm{arcsec}$ pixels, and a $200\,\mathrm{km}\,\mathrm{s}^{-1}$ velocity bandwidth sampled in $50$ channels. $1\,\mathrm{mJy}\,\mathrm{beam}^{-1}$ Gaussian white noise (RMS, after beam convolution) is added and the cubes are convolved with a $15\,\mathrm{arcsec}$ (FWHM; $\approx3.3\,\mathrm{kpc}$, giving about $6$ beams across the diameter of the disc) circular Gaussian beam.

We then measure rotation curves from these data cubes. We determine the apparent inclination from the apparent axis ratio, $\cos i_{\mathrm{app}}=\frac{b_{\mathrm{app}}}{a_{\mathrm{app}}}$, of the isophote enclosing half of the light. This implies the assumption of a thin axisymmetric disc; correcting for disc thickness here has minor consequences and is discussed below in Sec.~\ref{subsec:caveats}. We also note that this isophote is in general not an ellipse for a triaxial disc with exponential profiles in the radial and vertical directions. The apparent axis ratio is given approximately\footnote{The approximation is valid for the shape of the isophote containing half of the light for a disc with exponential profiles in the radial and vertical directions. It approximates $\cos{i_{\mathrm{app}}}$ to better than $0.05$ across the parameter ranges that we sample.} by:
\begin{equation}
\frac{b_{\mathrm{app}}}{a_{\mathrm{app}}} \approx \begin{cases}
\frac{b}{a}\left(\left(\cos i_{\mathrm{true}}\right)^{p} + \left(0.834\left(\frac{b}{a}\right)^{-1}\frac{c}{a}\sin i_{\mathrm{true}}\right)^{p}\right)^{\frac{1}{p}} \\ \quad \text{inclined around major axis},\\
\left(\frac{b}{a}\right)^{-1}\left(\left(\cos i_{\mathrm{true}}\right)^{p} + \left(0.834\frac{c}{a}\sin i_{\mathrm{true}}\right)^{p}\right)^{\frac{1}{p}} \\ \quad \text{inclined around intermediate axis},
\end{cases}
\label{eq:approx-ba}
\end{equation}
with $p=1.634$. We use simple 2D tilted-ring fits and fit an $\arctan$ function to the resulting rotation curves, then apply an inclination correction assuming this apparent inclination. The velocity error is determined by comparing the asymptotic velocity of the fitted and inclination-corrected $\arctan$ curve and the `true' $\arctan$ curve used to construct the models.

The $432$ \textsc{martini} models were then used as a grid sampling combinations of $i_{\mathrm{true}}$, $\frac{b}{a}$ and $\frac{c}{a}$. We build up a mock survey of $5\,120\,000$ galaxies by sampling values from our assumed $\frac{b}{a}$, $\frac{c}{a}$ and a uniform distribution for $\cos i_{\mathrm{true}}$ and linearly interpolating the apparent inclination, apparent rotation speed, and apparent surface brightness between the grid sampling points. We assign the apparent surface brightnesses based on sampling the $\Sigma_{\mathrm{true}}$ distribution and an approximate\footnote{The approximation is valid for the average surface brightness within an isophote containing half of the light for a disc with exponential profiles in the radial and vertical directions. It is accurate to better than $0.02\,\mathrm{mag}\,\mathrm{arcsec}^{-2}$ across the parameter ranges that we sample.} generalization of Eq.~(\ref{eq:Sig_app}) for $\frac{c}{a}>0$:
\begin{equation}
\Sigma_{\mathrm{app}}-\Sigma_{\mathrm{true}}\approx\begin{cases}
\frac{2.5}{p}\log\left(\left(\cos i_{\mathrm{true}}\right)^{p} + \left(0.834\frac{c}{a}\left(\frac{b}{a}\right)^{-1}\sin i_{\mathrm{true}}\right)^{p}\right)\\
\quad \text{inclined around major axis},\\
\frac{2.5}{p}\log\left(\left(\cos i_{\mathrm{true}}\right)^{p} + \left(0.834\frac{c}{a}\sin i_{\mathrm{true}}\right)^{p}\right)\\
\quad \text{inclined around intermediate axis},
\end{cases}
\label{eq:approx-Sig}
\end{equation}
with $p=1.634$. We use the same set of `intrinsic' parameters for two sets of mock survey galaxies, one inclined around the major axis, and the other inclined around the intermediate axis.

\begin{figure}
	\includegraphics[width=\columnwidth]{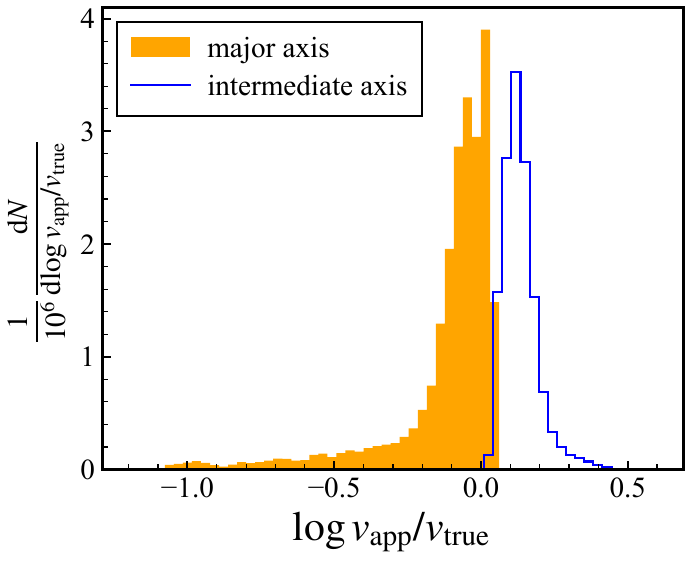}
    \caption{The distribution of apparent rotation speeds $v_{\mathrm{app}}$ under the assumption of a thin axisymmetric disc relative to true rotation speeds $v_{\mathrm{true}}$ for a population of `observed' galaxies. This is similar to Fig.~\ref{fig:ana_hist}, but here the axis ratios $\frac{b}{a}$ and $\frac{c}{a}$, and the intrinsic surface brightnesses $\Sigma_\mathrm{true}$ of the underlying population are drawn from the distributions illustrated in Fig.~\ref{fig:dists}. Inclinations are still uniformly distributed in $\cos i_{\mathrm{true}}$, and the same selection cuts are applied. This dilutes but does not destroy the systematic bias towards $v_{\mathrm{app}}/v_{\mathrm{true}}<1$.}
    \label{fig:num_hist}
\end{figure}

We apply the same selection cuts on apparent inclination ($i_{\mathrm{app}}>30^{\circ}$) and surface brightness ($24<\Sigma_{\mathrm{app}}/\mathrm{mag}\,\mathrm{arcsec}^{-2}<25$) as for our analytic model. For this `measurable' population ($1\,118\,594$ galaxies, 22~per~cent of all model galaxies), the distribution of apparent gas velocities relative to the true rotation speed, $v_{\mathrm{app}}/v_{\mathrm{true}}$, is shown in Fig.~\ref{fig:num_hist}. As for the simpler model (Fig.~\ref{fig:ana_hist}), there is a bias towards underestimation of the velocities. However, this more detailed model's features weaken the bias: the peak of the distribution has shifted closer to agreement with the true value, and the breadth of the distribution has expanded on both sides to fill the region around the point of perfect agreement, as expected since we sample values close to $\frac{b}{a}=1$ in the population. Once again, we note that of the $1\,424\,557$ galaxies that survive the initial surface brightness cut, $\approx 21$~per~cent ($305\,963$) are subsequently excluded by the inclination cut and the requirement that $\cos i_{\mathrm{app}}\leq 1$. Importantly, these galaxies still pass the surface brightness selection and should therefore still be present in survey catalogues. In particular, those with $\cos i_{\mathrm{app}}> 1$ should be recognizable by the misalignment of their kinematic and geometric major axes, highlighting unambiguous cases where the assumption of a thin, circular disc is untenable. We will return to this prediction of our models in Sec.~\ref{subsec:incompatible-geometry}.

\section{Discussion and conclusions}
\label{sec:conclusion}

Our models demonstrate that a surface brightness- and inclination-selected sample can lead to a bias towards rotation speed underestimates when the underlying galaxy population has elliptically-elongated discs. This bias must be very strong to explain the $6$ galaxies highlighted by \citet{2019ApJ...883L..33M}. If these should in reality fall on the BTFR but have been placed at much lower velocities because they have elliptically-elongated discs and have been preferentially selected from an underlying population, then the bias must be strong enough to cause rotation speed misestimates of a factor of $\frac{1}{2}$ to $\frac{1}{4}$ (i.e. $\log v_{\mathrm{app}}/v_{\mathrm{true}}\approx-0.5$) for $6$ out of $6$ galaxies. This means that the probability of sampling a galaxy with $\log v_{\mathrm{app}}/v_{\mathrm{true}}\gtrsim0$ must be very small for this interpretation to be viable.

\begin{figure}
	\includegraphics[width=\columnwidth]{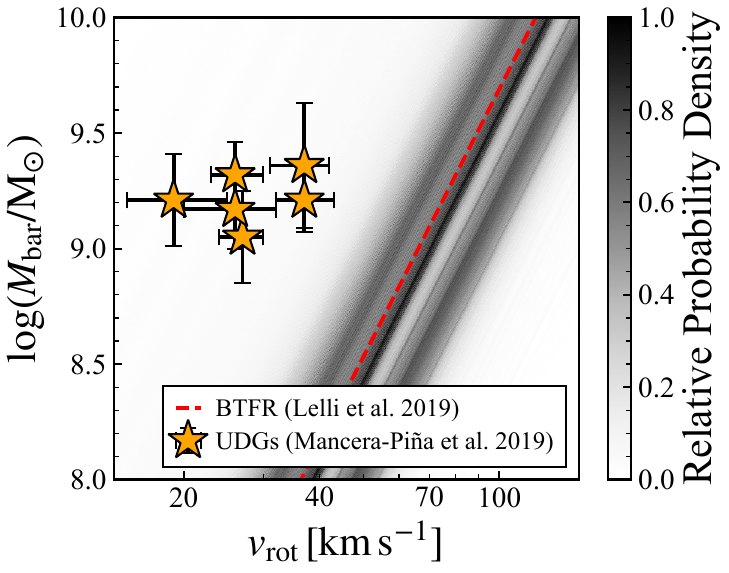}
    \caption{Our model predictions from Fig.~\ref{fig:num_hist} `painted on' to a representative observed BTFR \citep[][dashed line]{2019MNRAS.484.3267L}. Under the assumption that $M_{\mathrm{bar}}$ is measured accurately and that UDGs intrinsically lie on the BTFR with no (or very little) scatter, our model predicts the distribution of rotation velocities $v_{\mathrm{rot}}$ that would be observed if UDGs have elliptically-elongated discs that are not accounted for in measuring their rotation velocities (greyscale background), under the assumptions given in Sec.~\ref{sec:real}. The model falls far short of explaining the strong systematic offset from the BTFR observed for the UDGs in the sample of \citet[][star markers and error bars]{2019ApJ...883L..33M}.}
    \label{fig:BTFR}
\end{figure}

At a glance, our simplest model (Sec.~\ref{sec:Illu}) suggests that this may be a promising line of reasoning: there are a factor of $\approx5$ more galaxies with underestimated velocities than overestimated velocities, and the typical underestimate is by a factor of $\approx0.6$, in the distributions shown in Fig.~\ref{fig:ana_hist}. However, this assumes that all galaxies are identical and, in particular, have $\frac{b}{a}=0.6$. When we make assumptions consistent with a broadly more plausible galaxy population (Sec.~\ref{sec:real}), the bias is greatly weakened (Fig.~\ref{fig:num_hist}) and falls far short of providing a viable explanation for the UDGs lying well off of the BTFR. We illustrate this in Fig.~\ref{fig:BTFR}. Here we assume that the UDGs in reality lie on a tight BTFR shown by the dashed line, here taken to be that determined from flat rotation speeds by \citet[][the one defined by $V_{\mathrm{f}}$ in their notation]{2019MNRAS.484.3267L}. The sum of the two distributions plotted in Fig.~\ref{fig:num_hist} illustrates the expected distribution of inferred velocities at fixed $M_{\mathrm{bar}}$ if UDG discs are triaxial as described by the distributions in Fig.~\ref{fig:dists}; we plot this distribution centred on the BTFR at each $M_{\mathrm{bar}}$ as a greyscale image in Fig.~\ref{fig:BTFR}. This illustrates directly that the probability density is concentrated around the BTFR within $<0.3\,\mathrm{dex}$ in velocity, and that it is nearly zero in the vicinity of the measurements of \citet{2019ApJ...883L..33M}.

In this section we discuss two contributions to the galaxy population that further weaken the argument for an explanation in terms of elliptically-elongated discs (Secs.~\ref{subsec:other-axes} \& \ref{subsec:incompatible-geometry}). We remark on a few other miscellaneous points in Sec.~\ref{subsec:caveats}, before summarizing in Sec.~\ref{subsec:summary}.

\subsection{Galaxies inclined around other axes}
\label{subsec:other-axes}

\begin{figure}
    \centering
    \includegraphics[width=0.92\columnwidth]{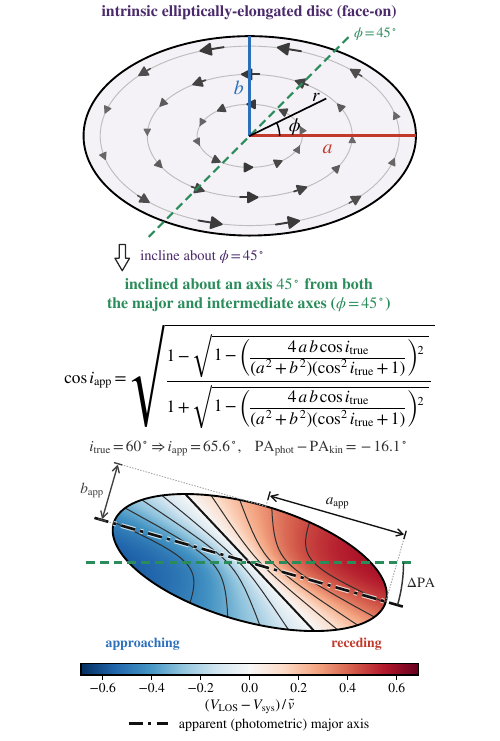}
	  \includegraphics[width=\columnwidth]{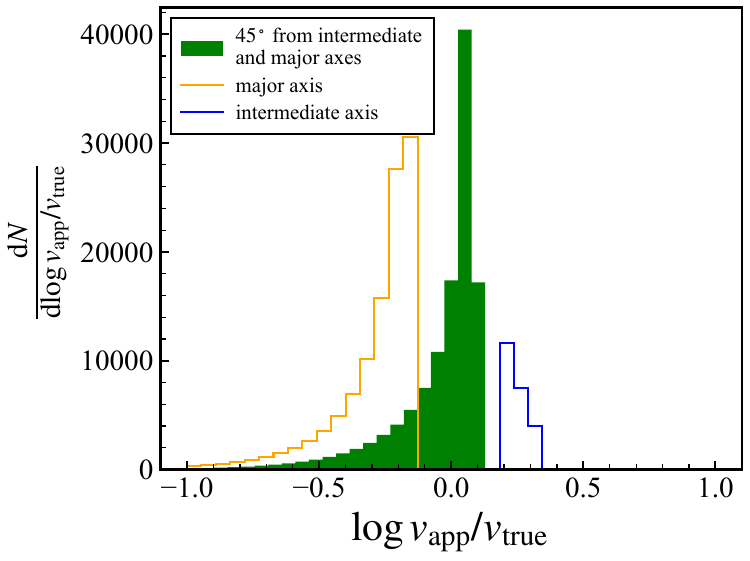}
    \caption{Schematic illustration of the influence of galaxies inclined around an axis $45^{\circ}$ from both the major and intermediate axes of the elliptically-elongated disc on the distribution of apparent rotation speeds $v_{\mathrm{app}}$ relative to true rotation speeds $v_\mathrm{true}$. The axis ratios are fixed to $\frac{b}{a}=0.6$ and $\frac{c}{a}=0$ and the intrinsic surface brightness to $\Sigma_{\mathrm{true}}=25\,\mathrm{mag}\,\mathrm{arcsec}^{-2}$. The schematic, similar to those in Fig.~\ref{fig:schematic}, shows the disc after it is inclined around this axis, with the projected axes and apparent inclination angle labelled. The lower panel repeats the histograms shown in Fig.~\ref{fig:ana_hist} with open curves, and shows the population inclined around the new axis with the filled histogram. The distribution of rotation speed errors for these galaxies is intermediate between those for galaxies inclined around the major and intermediate axes. A realistic population including all viewing angles would therefore have a distribution of rotation speed errors where the trough between the two peaks seen in Fig.~\ref{fig:num_hist} is `filled in', leading to a single broad peak skewed towards $v_{\mathrm{app}}/v_{\mathrm{true}}<1$.}
    \label{fig:int_hist}
\end{figure}

For simplicity of explanation and implementation, all of our model galaxies so far have been inclined exactly along either their major axis or intermediate axis. In reality, the position angle of the inclination axis should be uniformly distributed. This has two consequences. First, galaxies inclined about other axes would further, and strongly, dilute the bias towards rotation speed underestimates ($v_{\mathrm{app}}/v_{\mathrm{true}}<1$) that arises in our models. We illustrate by inclining galaxies from our illustrative model with $\frac{b}{a}=0.6$ (Sec.~\ref{sec:Illu}) around an axis $45^{\circ}$ from both the major and intermediate axes. The resulting distribution of rotation speed errors is shown in Fig.~\ref{fig:int_hist}. The distribution peaks at $\log v_{\mathrm{app}}/v_{\mathrm{true}}=0$ (although with a skew towards negative values), which begins to `fill in' the gap in the overall distribution between the contributions from galaxies inclined around their major and intermediate axes. A continuous distribution of inclination axis directions would therefore more smoothly `fill in' the distribution around $\log v_{\mathrm{app}}/v_{\mathrm{true}}=0$, although a skew towards negative values would remain. In conjunction with the broadening and smoothing of the distributions observed in our more realistic model (Sec.~\ref{sec:real}), mostly driven by the distribution assumed for $\frac{b}{a}$, our overall prediction is that a skew towards negative values remains, but that the distribution peaks near $\log v_{\mathrm{app}}/v_{\mathrm{true}}=0$. These estimates are guided by the sum of the three distributions shown in Fig.~\ref{fig:int_hist} that serves as an approximation to the total distribution for the illustrative model with $\frac{b}{a}=0.6$, and a comparison of Figs.~\ref{fig:ana_hist} \& \ref{fig:num_hist}.

\subsection{Galaxies with misaligned geometric and kinematic major axes}
\label{subsec:incompatible-geometry}

A second consequence of galaxies with elliptically-elongated discs is shown schematically in Fig.~\ref{fig:int_hist}. Such galaxies have `twisted', skew-symmetric iso-velocity contours and misaligned kinematic and geometric major axes. A related effect arises when an elliptically-elongated disc is mildly inclined around (approximately) its intermediate axis, leading to a kinematic major axis nearly perpendicular to the geometric major axis (corresponding to the unphysical $\cos i_{\mathrm{app}}>1$ in our model formalism). We have removed the latter from the samples plotted in Figs.~\ref{fig:ana_hist} \& \ref{fig:num_hist} on the grounds that they would be recognized as unsuitable for kinematic modelling. However, they make up $12$~per~cent of our `observable' sample in our more realistic model, so they should appear occasionally in blind surveys. Therefore, if elliptically-elongated discs are common in gas-rich UDGs and prominent enough to drive strong rotation speed errors, then UDGs should sometimes be observed with strongly misaligned geometric and kinematic major axes. We remark that in less extreme cases the apparent geometry is quite round, so the geometric major axis may be difficult to define and such galaxies could be mistaken for intrinsically round, nearly face-on discs.

We have inspected published velocity fields of UDGs and other low-surface brightness galaxy samples and comment briefly on a few interesting objects:
\begin{itemize}
\item \citet{2021ApJ...909...19G} describe the sample of $12$ H\,\textsc{i}-rich UDGs from which the \citet{2019ApJ...883L..33M} sample is drawn. They remark that the kinematic major axes of AGC~122966, AGC~229110 and AGC~248937 are misaligned with their H\,\textsc{i} morphological major axes. Of these, only AGC~122966 is included in the \citet{2019ApJ...883L..33M} sample.
\item The sample of dwarf galaxies studied by \citet{2024A&A...692A.217S}\footnote{See \url{doi.org/10.5281/zenodo.13898043} for velocity field images.} includes some UDGs. AGC~239112 is classified as a UDG and appears to have a kinematic major axis strongly misaligned with the optical major axis. The authors note that its H\,\textsc{i} morphology is very irregular and do not place it on the BTFR because they cannot estimate a reliable inclination from the H\,\textsc{i} morphology. UGCA~363 is not classified as a UDG, but misses the surface brightness threshold by only $\approx0.2\,\mathrm{mag}\,\mathrm{arcsec}^{-2}$. The authors comment that it has a disturbed morphology and an `apparent complete misalignment between the morphological and kinematic position angle in H\,\textsc{i} as well as the misalignment between the optical position angle and the kinematic one', and therefore do not attempt kinematic modelling. 
\item \citet{2025PASA...42...87O} study a sample of low-surface brightness galaxies (fainter than $23\,\mathrm{mag}\,\mathrm{arcsec}^{-2}$ average in the $g$-band within the effective radius). Visual inspection reveals that a few of these (e.g. WALLABY J125721-171102, J132328-172821, J132931-181615 and J132422-162744) show hints of misalignment between the kinematic and geometric major axes in H\,\textsc{i}, but we caution that all sources are barely spatially resolved ($\approx2$--$4$ beams across), detected at low signal-to-noise, and that optical morphologies are not analysed in this study. They may provide interesting targets for follow-up. \item \citet{2026MNRAS.548ag777M} obtained spatially-resolved H\,\textsc{i} observations of a sample of $6$ galaxies selected as appearing baryon dominated based on spatially unresolved H\,\textsc{i} spectra \citep{2020NatAs...4..246G}; these are not specifically classified as UDGs. The sample includes AGC~220901 and UGC~9500 that both have a kinematic major axis approximately perpendicular to the geometric major axis in the optical (in both cases the H\,\textsc{i} morphology is close to round), and AGC~733302 where the kinematic major axis is misaligned with both the optical and H\,\textsc{i} geometric major axes. Interestingly, the authors measure a rotation speed and baryonic mass for UGC~9500 that would place it well to the right of the BTFR (high rotation speed at fixed baryonic mass), although this hinges on a very large inclination correction to the rotation speed. 
\end{itemize}
In summary, these examples provide hints that some individual galaxies with low surface brightness and/or UDGs may indeed host approximately elliptically-elongated discs that could bias rotation speed measurements (but these could also be otherwise strongly perturbed systems). However, together with the considerations in Sec.~\ref{subsec:other-axes}, it is difficult to argue that this mechanism is able to drive the sample of \citet{2019ApJ...883L..33M} well off of the BTFR.

\subsection{Other considerations}
\label{subsec:caveats}

\subsubsection{Misalignments between stellar and gas shapes}

We have assumed that the distribution of H\,\textsc{i} gas, from which we make our rotation speed measurements, is the same as the distribution of stars, from which we calculate surface brightnesses. We also assume that the two components have the same scale heights (parametrized by $\frac{c}{a}$) in Section~\ref{sec:real}. We have so far been agnostic as to the origin of the elliptical elongation of the discs in our models. The most plausible source that could apply systematically across all UDGs in the population is that the shapes of their stellar and gas components follow that of a dynamically dominant dark matter component. Indeed, \citet{2018MNRAS.476.2168M} and \citet{2025ApJ...986..138K} show examples of stellar and (in the former) gas components aligned with their host dark matter haloes' shapes (although with $\frac{c}{a}$ smaller than that of the halo at the mass scale relevant here -- $M_{\star}\gtrsim 10^{7.5}\,\mathrm{M}_{\odot}$, consistent with our assumed distribution in Sec.~\ref{sec:real}) and argue that such alignment should be widespread. However, for gas, \citet{2023MNRAS.522.3318D} remark that there is no stable configuration for a gas disc in a prolate or triaxial potential such that while gas discs do tend to align with their host halo's shape, the alignment is transient as the disc `wobbles' around the unstable aligned configuration. Furthermore, UDGs and other low surface brightness galaxies are observed to have misaligned stellar and gas shapes. Some examples are cited in Sec.~\ref{subsec:incompatible-geometry} above, but we caution that apparent misalignment in shallow observations can sometimes turn out to be spurious when deeper data are collected \citep[e.g.][]{2024A&A...689A.344M}. 

Most shape mismatches and misalignments should merely add `noise' to the predictions of our models, e.g. broadening the distributions in Fig.~\ref{fig:int_hist} and therefore strengthening our conclusion that the bias in the measured velocities is not likely strong enough to explain the observed outliers from the BTFR. One plausible systematic bias is that gas discs could be thinner than the stellar distribution in the same galaxy since the gas is dissipative and therefore able to settle back into a thinner configuration after any perturbation. This effect goes in the sense of making elliptically-elongated discs more plausible as an explanation for the BTFR outliers, but only weakly: we have checked that setting all gas discs to $\frac{c}{a}=0.1$ in our model in Sec.~\ref{sec:real} (while the stellar component is still drawn from the same distribution of thicknesses) does not change our overall conclusion.

\subsubsection{Off-plane rotational lag}

Our treatment of vertical rotational lagging (Eq. \ref{eq:vel_falloff}) is simple, imposing the same physical gradient in rotational velocity independent of the intrinsic shape of each galaxy. In principle, the vertical gradient in rotation speed should be self-consistently tied to a gravitational potential and the structure of the gas disc. However, we would not expect a more sophisticated treatment of this lag to have a greater impact on our results than variations in disc thickness and, as mentioned above, fixing $\frac{c}{a}=0.1$ for all gas discs does not change our overall conclusions.

\subsubsection{Assumed surface brightness distribution}

The intrinsic (inclination-corrected) surface brightness distribution for UDGs is not well characterized observationally. This means that the distribution that we have assumed for this parameter (Fig.~\ref{fig:dists}) is particularly uncertain. We chose a constant slope for the distribution based on the following considerations (the truncation points are discussed in Sec.~\ref{sec:real}). We considered four general cases:
\begin{itemize}
\item a distribution favouring higher surface brightnesses;
\item a distribution favouring lower surface brightnesses;
\item a distribution favouring lower surface brightnesses but truncated at the low surface brightness end at a $\Sigma_{\mathrm{true}}$ value that can affect the $\Sigma_{\mathrm{app}}$ distribution;
\item a distribution flat in surface brightness.
\end{itemize}
Fainter galaxies being more common is a feature of essentially all galaxy populations, so we ruled out the first option, and favoured the second. However, a flatter distribution strengthens the bias towards underestimated velocities ($\frac{v_{\mathrm{app}}}{v_{\mathrm{true}}}<1$), so we chose the flat distribution as a plausible limiting case that is in this sense a conservative choice for our purposes. The third option is also of interest since it is both plausible and imposing a truncation leaving only galaxies with higher surface brightnesses strengthens the bias in $\frac{v_{\mathrm{app}}}{v_{\mathrm{true}}}$. However, with no observational or theoretical motivation to fix a truncation at any particular value, we opted for the simpler, flat distribution.

\subsubsection{Line width selection bias}

The ALFALFA survey from which the UDGs studied by \citet{2019ApJ...883L..33M} are ultimately selected has a sensitivity limit that jointly depends on 21-cm flux and line width \citep{2011AJ....142..170H,2022MNRAS.509.3268O}: at fixed H\,\textsc{i} mass and distance, a source with a narrower emission line has a higher contrast against a fixed noise background and is therefore easier to detect. In our model formalism, all else being equal a galaxy inclined around its major axis has a line width a factor of $\approx\left(\frac{b}{a}\right)$ narrower than the same galaxy inclined around its intermediate axis because of the variation of the orbital speed around the orbit and orientation of the line of nodes. This means that ALFALFA imposes a bias towards galaxies with underestimated velocities, which could call our overall conclusion into question if it were strong enough. However, $4$ of the $6$ galaxies in the \citet{2019ApJ...883L..33M} sample have H\,\textsc{i} fluxes and line widths placing them well away from the sensitivity limit of the survey, while the remaining two are in the region of $>50$~per~cent completeness. Supposing the most extreme assumption that all have $\frac{b}{a}\approx0.6$ and are inclined exactly around their major axes, they would be expected to have counterparts with line widths $\approx0.2\,\mathrm{dex}$ broader that are inclined around their intermediate axes. The majority of these (perhaps save $2$) would still have been detected by the survey, so taking into account that this is an extreme example for illustration, this bias is not strong enough to cause us to revise our conclusion.

\subsubsection{Treatment of inclination}

We have adopted a simple, thin disc motivated method to define the apparent inclinations of our model galaxies. Although we have not used one, a correction for the disc thickness would be appropriate for our models with $\frac{c}{a}>0$. Applying such a correction would increase the apparent inclination $i_{\mathrm{app}}$ for a given apparent axis ratio $\frac{b_{\mathrm{app}}}{a_{\mathrm{app}}}$, leading to smaller inclination corrections to the velocities and shifting the distributions for $\frac{v_{\mathrm{app}}}{v_{\mathrm{true}}}$ to lower values. In this sense our choice to use the thin disc assumption to determine inclinations makes our conclusions stronger. Correcting for disc thickness would also allow some additional galaxies to pass the $i_{\mathrm{app}}>30^{\circ}$ cut, which would add some galaxies to the distribution at both extremes (away from $v_{\mathrm{app}}/v_{\mathrm{true}}=1$). This removes some extreme outliers at low $v_{\mathrm{app}}/v_{\mathrm{true}}$, but also weakens the bias towards $v_{\mathrm{app}}/v_{\mathrm{true}}<1$, so the net influence on our main conclusion is ambiguous. This is however a weak effect overall given that we assume $\frac{c}{a}\leq0.3$, and in any case we are not attempting to precisely mimic the treatment of inclinations of \citet{2019ApJ...883L..33M}.

We have also assumed (through adopting the approximations in Eqs.~(\ref{eq:approx-ba}) \& (\ref{eq:approx-Sig})) that the apparent axis ratio can be accurately measured. This should be feasible from sufficiently deep optical data, but shape distortions from the beam in marginally-resolved H\,\textsc{i} data can bias the axis ratio measurement. This is usually towards rounder shapes, leading to larger (upwards) inclination corrections to rotation speeds, but also causing some additional galaxies to fail the $i>30^{\circ}$ selection. The net effect is again somewhat ambiguous, but for illustration if all galaxies appear rounder than they are their velocities are corrected by a larger factor and they appear to lie closer to the BTFR than they would have with accurately measured shapes, so this mechanism seems unlikely to change our overall conclusion.

What is clear overall is that the distribution of intrinsic $\frac{b}{a}$ (Fig.~\ref{fig:dists}) is the single modelling choice with the strongest influence on our main conclusion. Unless all UDGs are significantly elongated, i.e. $\frac{b}{a}\approx 0.6$, with $\frac{b}{a}\approx1$ being a very rare occurrence, it seems very difficult to attribute the UDGs lying well off of the BTFR to unmodelled elliptically-elongated morphologies. Additional deep, highly resolved observations of UDG H\,\textsc{i} kinematics \citep[e.g.][]{2026arXiv261114635M} may help to confirm whether UDGs are true outliers from the BTFR, or whether their offsets from the relation are driven by uncorrected systematic errors.

\subsection{Summary}
\label{subsec:summary}

We have explored whether non-axisymmetric disc geometry could provide a means to explain the UDGs lying well off the BTFR highlighted by \citet{2019ApJ...883L..33M}. Using a simple analytic model of a thin, elliptically-elongated ($\frac{b}{a}=0.6$) rotating disc, we have demonstrated how assuming an axisymmetric disc geometry (Fig.~\ref{fig:schematic}) can lead to strong systematic underestimates of rotation speed in a surface brightness- and inclination-selected galaxy sample (Fig.~\ref{fig:ana_hist}). However, under more realistic assumptions for the properties of the galaxy population (Fig.~\ref{fig:dists}), the bias is much weaker (Figs.~\ref{fig:num_hist} \& \ref{fig:int_hist}) -- enough that it does not provide a plausible means to reconcile the apparent rotation speeds of the UDGs with the expectation from the BTFR.

\section*{Acknowledgements}
We thank Pavel Mancera-Piña for helpful discussion and guidance on selection effects. The authors acknowledge support through a Royal Society Dorothy Hodgkin fellowship (DHF/R1/231105) held by KAO. FEFN was partially supported by a Royal Astronomical Society Undergraduate Summer Bursary. This work used the DiRAC@Durham facility managed by the Institute for Computational Cosmology on behalf of the STFC DiRAC HPC Facility (\url{www.dirac.ac.uk}). The equipment was funded by BEIS capital funding via STFC capital grants ST/K00042X/1, ST/P002293/1, ST/R002371/1 and ST/S002502/1, Durham University and STFC operations grant ST/R000832/1. DiRAC is part of the National e-Infrastructure. This research has made use of SciX, a scientific literature search and discovery platform.

For the purpose of open access, the authors have applied a Creative Commons Attribution (CC BY) licence to any Author Accepted Manuscript version arising from this submission.

Author contributions: FEFN led the work: implemented the models, carried out the analysis, prepared the figures (except Fig.~\ref{fig:schematic} and upper panel of Fig.~\ref{fig:int_hist} by DD) and drafted the manuscript. DD provided the ring fitting code and KAO created the \textsc{martini} models used in Sec.~\ref{sec:real}. DD and KAO edited the manuscript and contributed to project design and supervision.

\section*{Software}
The authors acknowledge the use of the Python library Matplotlib for data visualization and figure generation \citep[][]{Hunter2007}, the use of the open-source Python library NumPy for numerical computations and data processing in this work \citep[][]{Harris2020}, and the use of the GNU \textsc{parallel} utility \citep{Tange2026}.

\section*{Data Availability}
 
Our models can be reproduced based on the information provided. The \textsc{martini} software used in Sec.~\ref{sec:real} is open-source software distributed via the Python Package Index (\url{https://pypi.org/project/astromartini/}).

\bibliographystyle{mnras}
\bibliography{references}

\bsp
\label{lastpage}
\end{document}